\documentclass[superscriptaddress,twocolumn,aps,pra,10pt,floatfix,longbibliography]{revtex4-2}
\usepackage{graphicx}
\graphicspath{{figures/}}
\usepackage{amsthm,amsmath,amssymb,mathtools}
\usepackage[T1]{fontenc}
\usepackage[caption=false]{subfig}
\usepackage{xcolor}
\usepackage{bm}
\usepackage{braket}
\usepackage{booktabs}
\usepackage{algpseudocode}
\usepackage{float}
\usepackage[colorlinks=true,linkcolor=blue,citecolor=blue,urlcolor=blue]{hyperref}

\newcommand{\Jsoft}{J_{\mathrm{soft}}}
\newcommand{\Jhard}{J}
\newcommand{\overlap}{P_{\mathrm{opt}}}
\newcommand{\HC}{H_C}
\newcommand{\HM}{H_M}
\newcommand{\R}{\mathbb{R}}
\newcommand{\Cstar}{C^{*}}
\newcounter{catAlgorithm}
\providecommand{\catNewRefList}[1]{}

\begin{document}

\title{CDF-based Adaptive Thresholding QAOA}

\author{Kyeongan Park}
\affiliation{Department of Chemistry, Yonsei University, Seoul 03722, Republic of Korea}

\author{Hanwool Shin}
\affiliation{Department of Chemistry, Yonsei University, Seoul 03722, Republic of Korea}

\author{Gwonhak Lee}
\email{gwonhak.lee@ibm.com}
\affiliation{IBM Quantum, Seoul 07335, Republic of Korea}

\author{Joonsuk Huh}
\email{joonsukhuh@gmail.com}
\affiliation{Department of Chemistry, Yonsei University, Seoul 03722, Republic of Korea}
\affiliation{Department of Quantum Information, Yonsei University, Incheon 21983, Republic of Korea}
\affiliation{Department of Computational Science and Engineering, Yonsei University, Seoul 03722, Republic of Korea}

\begin{abstract}
The Quantum Approximate Optimization Algorithm (QAOA) minimizes the expectation value of a cost Hamiltonian, which does not maximize the probability of sampling optimal solutions. Tail objectives such as the Conditional Value-at-Risk (CVaR) are effective, but their best tail fraction depends on the problem and is known only after the optimization. Here, we propose CDF-based Adaptive Thresholding QAOA (CAT-QAOA), which maximizes the probability mass below an energy threshold, smoothed by a Gaussian cumulative distribution function (CDF). The threshold is a quantile of recent measurement samples and requires neither additional measurements nor the optimal energy. Only the classical objective changes, and CAT-QAOA uses the standard QAOA circuit without modification. We compare CAT-QAOA with standard QAOA and CVaR-QAOA under the same shot budget, in simulations of Ising spin glasses and random 3-regular graphs with up to 24 qubits. With a single fixed tail fraction, CAT-QAOA had a higher optimal-solution probability than standard QAOA for every problem class and size. Relative to CVaR-QAOA with its best tail fraction, it was comparable or lower on the spin glasses. On the 3-regular graphs, however, it had a higher optimal-solution probability at every size. CAT-QAOA was also more robust to the choice of the tail fraction than CVaR-QAOA. During the optimization, the threshold moved toward the optimal energy level. On 48 and 80 qubits of a superconducting processor, CAT-QAOA performed comparably to the baselines.
\end{abstract}

\maketitle

\section{Introduction}\label{sec:intro}

Combinatorial optimization is the problem of finding the best configuration from a discrete and often exponentially large set of feasible solutions. It arises across a broad range of practical domains, including logistics, network design, very-large-scale integration (VLSI) design, and scheduling~\cite{papadimitriou1998combinatorial,dantzig1959truck,magnanti1984network,shahookar1991vlsi,lenstra1977scheduling}. Classical exact solvers can in principle find globally optimal solutions, but for many NP-hard problems their worst-case runtime scales exponentially with problem size~\cite{garey1979computers,papadimitriou1998combinatorial,woeginger2003exact,cygan2016cnfsat}. Heuristic approaches such as simulated annealing~\cite{kirkpatrick1983optimization} and genetic algorithms~\cite{holland1975adaptation,whitley1994genetic} can often find approximate solutions at lower computational cost, but they do not guarantee optimality~\cite{blum2003metaheuristics}. Consequently, solving large combinatorial optimization problems remains challenging on classical hardware, motivating the search for alternative approaches~\cite{abbas2024challenges}. Quantum algorithms, such as quantum annealing and variational quantum algorithms (VQA), exploit superposition and interference to bias the sampling distribution toward candidate solutions with favorable objective values~\cite{kadowaki1998quantum,farhi2001adiabatic,albash2018adiabatic,farhi2014quantum,peruzzo2014vqe,cerezo2021variational,bharti2022nisq}.

\begin{figure*}[tbp]
\centering
\includegraphics[width=\textwidth]{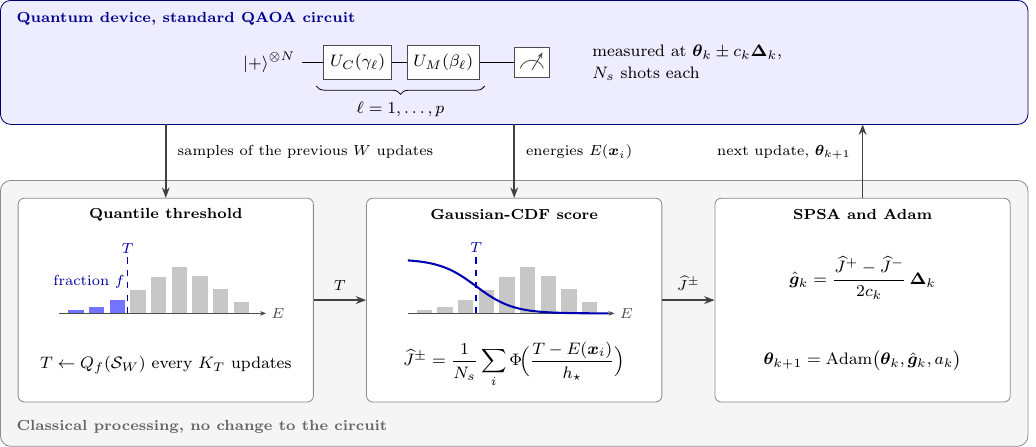}
\caption{Overview of CAT-QAOA. The standard QAOA circuit is measured at two perturbed parameter vectors. The energies of the sampled bitstrings are scored by a Gaussian CDF centered at the threshold $T$ with a fixed bandwidth $h_\star$. The two scores give the SPSA gradient estimate for an Adam update. Every $K_T$ updates, the threshold is reset to the $f$-quantile of the samples from the previous $W$ updates, without additional measurements.}
\label{fig:scheme}
\end{figure*}

Many combinatorial optimization problems can be formulated as quadratic unconstrained binary optimization (QUBO) problems, whose objective is defined over binary variables using linear and quadratic terms~\cite{glover2018tutorial,kochenberger2014ubqp,lucas2014ising}. This binary formulation is the standard input of the Quantum Approximate Optimization Algorithm (QAOA)~\cite{farhi2014quantum}, a representative VQA for combinatorial optimization on noisy intermediate-scale quantum (NISQ) devices~\cite{preskill2018nisq,cerezo2021variational,blekos2023review,zhou2020qaoa}. In QAOA, each candidate solution is represented by a computational basis bitstring, and the objective value of each bitstring is encoded into a cost Hamiltonian $\HC$. Under this encoding, the ground states of $\HC$ correspond to the optimal solutions of the original problem. Starting from the uniform superposition over all bitstrings, QAOA alternately applies a cost unitary, which assigns phases according to the objective values, and a mixer unitary, which redistributes amplitude among candidate bitstrings. This alternating structure produces a parameterized quantum state whose measurement distribution depends on the variational parameters $\bm\theta$. A classical optimizer then updates these parameters to minimize the expected energy of the cost Hamiltonian.

Although minimizing the expectation value reduces the average energy of the measurement distribution, it does not directly optimize the probability assigned to the ground states. Instead, the probability mass can be spread over many low-energy but suboptimal configurations. Since QAOA produces solutions by sampling from the measurement distribution, the mean energy and the ground-state sampling probability are not equivalent optimization goals~\cite{cerezo2021variational,barkoutsos2020cvar,li2020gibbs,kolotouros2022evolving}. In practice, the useful output of a sampling algorithm is the set of optimal and near-optimal solutions~\cite{danna2009select,mohseni2022ising}. This mismatch has motivated several QAOA variants that aim to increase the probability of sampling low-energy solutions~\cite{barkoutsos2020cvar,li2020gibbs,kolotouros2022evolving,amaro2022filtering,golden2021threshold}.

Conditional Value-at-Risk-QAOA (CVaR-QAOA)~\cite{barkoutsos2020cvar} replaces the expectation value with a tail-focused objective. Instead of averaging over the full measurement distribution, it evaluates the mean energy of a low-energy fraction of the sampled outcomes, whose size is controlled by an additional hyperparameter $\alpha$. Ascending-CVaR~\cite{kolotouros2022evolving} changes $\alpha$ during the optimization along a predetermined schedule. The Gibbs objective~\cite{li2020gibbs} weights low-energy samples exponentially with a temperature-like hyperparameter. Filtering variational quantum algorithms~\cite{amaro2022filtering} use filtering operators that favor low-energy states. Another approach, the threshold quantum alternating operator ansatz (Th-QAOA)~\cite{golden2021threshold,hadfield2019}, introduces an energy threshold into the circuit itself. An indicator function marks the basis states that satisfy the objective-value condition.

CVaR-QAOA is simple and effective, and it is widely used as a sampling-oriented objective~\cite{barkoutsos2020cvar,kolotouros2022evolving,barron2024provable}. However, the tail objectives depend on a hyperparameter whose suitable value is not known in advance. The ground-state probability reached at the end of the optimization can differ considerably between values of $\alpha$, and the best value differs between problems~\cite{barkoutsos2020cvar,kolotouros2022evolving}. In the region where the ground-state probability exceeds $\alpha$, the CVaR objective is already at its minimum and gives no further incentive to increase this probability~\cite{barkoutsos2020cvar}. A small $\alpha$ uses only a fraction $\alpha$ of the samples in each estimate, which increases its statistical variance for a fixed number of shots~\cite{barkoutsos2020cvar,kolotouros2022evolving}. The suitable $\alpha$ therefore depends on the ground-state probability that the circuit can reach, which differs from problem to problem. Th-QAOA does not require the ground-state energy, but it performs a separate threshold search in an outer loop and encodes the threshold indicator directly into the cost unitary. Grover-mixer Th-QAOA (GM-Th-QAOA) additionally uses a Grover mixer~\cite{golden2021threshold,bartschi2020grover}. The threshold oracle and the Grover mixer increase the circuit depth, the ancilla requirement, and the compilation overhead, which are important constraints on NISQ hardware~\cite{preskill2018nisq}.

In this work, we propose CDF-based Adaptive Thresholding QAOA (CAT-QAOA), where CDF denotes the cumulative distribution function. CAT-QAOA uses the probability mass below an energy threshold as its objective function instead of the mean energy of the low-energy tail. This objective directly measures how much of the measurement distribution lies in a target low-energy region. When the threshold reaches the ground-state energy, the objective becomes the ground-state probability itself and continues to reward any further increase. Since the threshold appears only in the classical objective function, the standard QAOA ansatz is used without modification.

If this probability mass is evaluated with a hard indicator function, bitstrings whose energies exceed the threshold contribute nothing to the objective function, even when they are close to it. Therefore, CAT-QAOA replaces the hard indicator with a smooth surrogate based on the Gaussian CDF. The surrogate assigns a partial score to states near the threshold, so that more samples contribute to the estimate of the objective under finite-shot sampling.

The threshold is set from the measurement samples themselves. At regular intervals, it is moved to the energy that a fixed fraction $f$ of the recent samples has reached. The threshold therefore follows the measurement distribution toward lower energies, without prior knowledge of the optimal energy and without additional measurements. Because it is a quantile of many samples rather than the lowest observed energy, a single low-energy sample does not move it. The tail fraction $f$ corresponds to $\alpha$ in CVaR-QAOA. Unlike $\alpha$, however, $f$ is fixed to a small value and requires no search over its range.

We compare CAT-QAOA with standard QAOA and CVaR-QAOA. For a fair comparison, all methods use the same shot budget, the same number of parameter updates, and the same optimizer. They also use the same standard QAOA ansatz, so that no method is favored by a circuit designed for it. The methods then differ only in the objective function, and a difference in the results can be attributed to the objective. The comparison uses noise-free finite-shot simulations of three problem classes with up to 24 qubits. They comprise Hardware Grid problems~\cite{harrigan2021planar}, which are hardware-native Ising spin glasses on a square lattice, with and without a field, and random 3-regular graphs~\cite{farhi2014quantum,zhou2020qaoa}. CVaR-QAOA is a strong baseline in these simulations, but its best $\alpha$ differs between the problem classes and sizes and is identified only after the optimization. CAT-QAOA with a single fixed tail fraction has a higher optimal-solution probability than standard QAOA for every class and size. Relative to CVaR-QAOA with its best $\alpha$, it is comparable on the Hardware Grid problems, lower when a field is added, and higher on the random 3-regular graphs. Moreover, CAT-QAOA is more robust to the choice of the tail fraction than CVaR-QAOA. We also perform experiments on 48 and 80 qubits of a superconducting quantum processor. To reduce the effect of hardware noise, these experiments use graphs that fit the hardware topology and a small number of QAOA layers.

The overall workflow of CAT-QAOA is illustrated in Fig.~\ref{fig:scheme}. The quantum device runs the standard QAOA circuit, and all remaining steps are classical. The sampled energies are scored by the Gaussian CDF, the scores of two perturbed parameter vectors give a gradient estimate, and the threshold is reset from the same samples. This simple procedure requires no outer loop, no additional circuit, and no restart of the optimizer.

The remainder of this paper is organized as follows. Section~\ref{sec:method} presents CAT-QAOA in detail, from the background on QAOA and the sub-threshold probability-mass objective to the threshold and the optimization procedure. Section~\ref{sec:classical} compares CAT-QAOA with standard QAOA and CVaR-QAOA in classical simulations of three problem classes. Section~\ref{sec:hardware_experiments} reports the experiments on quantum hardware. Section~\ref{sec:conclusion} summarizes our findings and discusses future directions. The Appendix lists the simulation settings and additional results.

\section{Methods}\label{sec:method}

In the introduction, we described the mismatch between the expectation-value objective and the goal of sampling optimal solutions, and introduced CAT-QAOA as an objective that targets the low-energy probability mass. In this section, we present the details of CAT-QAOA. Section~\ref{sec:problem} reviews the cost function and standard QAOA. Section~\ref{sec:obj-hard} introduces the sub-threshold probability-mass objective, and Sec.~\ref{sec:soft} replaces its hard indicator with a Gaussian-CDF score. Section~\ref{sec:quantile} sets the threshold from a quantile of the measurement samples. Section~\ref{sec:opt-loop} describes the optimization procedure, which is shared by all methods compared in this work.

\subsection{Background}\label{sec:problem}

Following the original formulation of QAOA~\cite{farhi2014quantum}, we consider a cost function on a graph $G=(\mathcal{V},\mathcal{E})$ with $N=|\mathcal{V}|$ vertices. It is a sum of terms, each of which is 1 when it is satisfied and 0 otherwise. A bitstring $\bm{x}\in\{0,1\}^N$ assigns the spin $z_i=1-2x_i$ to vertex $i$, and each edge carries a sign $s_{ij}\in\{+1,-1\}$. The cost function is
\begin{equation}\label{eq:cost}
  C(\bm{x}) = \sum_{(i,j)\in\mathcal{E}} \frac{1-s_{ij}z_iz_j}{2} + g\sum_{i\in\mathcal{V}}\frac{1+z_i}{2},
\end{equation}
where $g\in\{0,1\}$ indicates whether a uniform field term is included. Each edge defines one term. An edge with $s_{ij}=+1$ is satisfied when its endpoints differ, and an edge with $s_{ij}=-1$ is satisfied when they agree. For $g=1$, each vertex adds a field term, which is satisfied when $x_i=0$. The cost function is related to the Ising energy
\begin{equation}\label{eq:ising}
  E_{\mathrm{Ising}}(\bm{z}) = \sum_{(i,j)\in\mathcal{E}} s_{ij}z_iz_j - g\sum_{i\in\mathcal{V}} z_i
\end{equation}
by $C(\bm{x})=\bigl(|\mathcal{E}|+gN-E_{\mathrm{Ising}}(\bm{z})\bigr)/2$. Maximizing $C(\bm{x})$ is therefore equivalent to minimizing an Ising energy with the couplings $s_{ij}=\pm1$ and, for $g=1$, a uniform field~\cite{lucas2014ising}. For $s_{ij}=+1$ on all edges and $g=0$, Eq.~\eqref{eq:cost} is the cut value of the unweighted MaxCut problem~\cite{farhi2014quantum,lucas2014ising}, a standard benchmark for approximation algorithms~\cite{goemans1995maxcut,hastad2001optimal,khot2007optimal,dunning2018maxcut}.

The problem is to find a bitstring that maximizes $C(\bm{x})$. We denote the optimal value by $\Cstar=\max_{\bm{x}}C(\bm{x})$ and the set of optimal bitstrings by $X_{\mathrm{opt}}$. For consistency with the ground-state formulation of QAOA, we define the energy
\begin{equation}\label{eq:energy}
    E(\bm{x}) \coloneqq -C(\bm{x}),
\end{equation}
so that the optimal bitstrings are the ground states with energy $E_0=-\Cstar$. Every term has unit weight, so that the energy levels are integers.

The energy is encoded into the diagonal cost Hamiltonian
\begin{equation}\label{eq:HC}
  \HC = -\sum_{(i,j)\in \mathcal{E}} \frac{I-s_{ij}Z_iZ_j}{2} - g\sum_{i\in\mathcal{V}}\frac{I+Z_i}{2},
\end{equation}
which satisfies $\HC\ket{\bm{x}}=E(\bm{x})\ket{\bm{x}}$. Here, $I$ is the identity operator and $Z_i$ is the Pauli-$Z$ operator on qubit $i$. A depth-$p$ QAOA circuit prepares the state~\cite{farhi2014quantum,hadfield2019,zhou2020qaoa,blekos2023review}
\begin{equation}\label{eq:qaoa}
  \ket{\psi(\bm\theta)} \coloneqq
  U_M(\beta_p)U_C(\gamma_p)\cdots
  U_M(\beta_1)U_C(\gamma_1)\ket{+}^{\otimes N},
\end{equation}
with the cost unitary $U_C(\gamma)\coloneqq\mathrm{e}^{-\mathrm{i}\gamma\HC}$, the mixer unitary $U_M(\beta)\coloneqq\mathrm{e}^{-\mathrm{i}\beta\HM}$, the transverse-field mixer $\HM\coloneqq\sum_{i}X_i$, and the parameters $\bm\theta\coloneqq(\gamma_1,\beta_1,\ldots,\gamma_p,\beta_p)\in\R^{2p}$. Measurement in the computational basis samples a bitstring from the Born-rule distribution
\begin{equation}\label{eq:probability}
  p_{\bm\theta}(\bm{x}) = \left|\braket{\bm{x}|\psi(\bm\theta)}\right|^2.
\end{equation}
Standard QAOA minimizes the energy expectation
\begin{equation}\label{eq:exp-obj}
  \bar{E}(\bm\theta) \coloneqq \bra{\psi(\bm\theta)}\HC\ket{\psi(\bm\theta)} = \sum_{\bm{x}} p_{\bm\theta}(\bm{x})\, E(\bm{x}).
\end{equation}
The quantity of interest for a sampling algorithm is instead the optimal-solution probability
\begin{equation}\label{eq:overlap-def}
  \overlap \coloneqq \sum_{\bm{x}\in X_{\mathrm{opt}}} p_{\bm\theta}(\bm{x}),
\end{equation}
which is computed exactly from the statevector in the simulations. The expectation value reduces the entire distribution to its mean energy. A low expectation value can be reached by assigning probability to many low-energy but suboptimal configurations, rather than by concentrating it on the ground states. Therefore, reducing $\bar{E}(\bm\theta)$ and increasing $\overlap$ are related but not equivalent objectives~\cite{barkoutsos2020cvar,li2020gibbs,kolotouros2022evolving}.

\subsection{Sub-threshold probability-mass objective function}\label{sec:obj-hard}

Given an energy threshold $T\in\R$, we define
\begin{equation}\label{eq:J-hard}
  \Jhard(\bm\theta;\,T) \coloneqq \sum_{\bm{x}} p_{\bm\theta}(\bm{x})\; \mathbb{I}\!\bigl[E(\bm{x})\le T\bigr],
\end{equation}
where the hard indicator function is
\begin{equation}\label{eq:indicator}
  \mathbb{I}\!\bigl[E(\bm{x})\le T\bigr] = \begin{cases} 1, & E(\bm{x})\le T,\\ 0, & E(\bm{x}) > T. \end{cases}
\end{equation}
The value $\Jhard(\bm\theta;T)$ is the probability mass that the QAOA measurement distribution assigns to bitstrings with energy not exceeding $T$. If the ground-state energy level is the only energy level not exceeding $T$, this objective equals $\overlap$. More generally, it targets a low-energy region without requiring prior knowledge of $X_{\mathrm{opt}}$.

The objective uses only the measured bitstrings and their energies. It therefore applies to any parameterized circuit that produces samples. In this work, all methods use the standard QAOA ansatz, so that the comparison is not influenced by the choice of the circuit.

\subsection{Gaussian-CDF-based surrogate objective function}\label{sec:soft}

Under the hard indicator of Eq.~\eqref{eq:indicator}, bitstrings whose energies exceed the threshold contribute nothing to $\Jhard$, even when they are close to it. Thus, only a few samples contribute to the estimate of the objective when a small probability mass lies below the threshold. We replace the hard indicator with a smooth score in the energy domain. For the Gaussian kernel with bandwidth $h>0$,
\begin{equation}\label{eq:kernel}
  K_h(v) \coloneqq \frac{1}{\sqrt{2\pi}\,h}\, \exp\!\Bigl(-\frac{v^2}{2h^2}\Bigr),
\end{equation}
the soft sub-threshold score of a state with energy $E$ is
\begin{equation}\label{eq:soft-score}
  s(E;\,T,h) \coloneqq \int_{-\infty}^{T} K_h(y-E)\,\mathrm{d}y = \Phi\!\left(\frac{T-E}{h}\right),
\end{equation}
where $\Phi(z)=\tfrac{1}{2}\bigl[1+\operatorname{erf}(z/\sqrt{2})\bigr]$ is the standard normal CDF and $\operatorname{erf}$ is the error function. The score is $1/2$ at the threshold, approaches one far below it, and approaches zero far above it. The soft objective function is
\begin{equation}\label{eq:Jsoft}
  \Jsoft(\bm\theta;T,h) \coloneqq \sum_{\bm{x}} p_{\bm\theta}(\bm{x})\,\Phi\!\left(\frac{T-E(\bm{x})}{h}\right),
\end{equation}
and it is estimated from $N_s$ measurement samples $\bm{x}_1,\ldots,\bm{x}_{N_s}\sim p_{\bm\theta}$ as
\begin{equation}
\label{eq:sampled_Jsoft}
\widehat{J}_{\mathrm{soft}}(\bm\theta;T,h) \coloneqq \frac{1}{N_s}\sum_{i=1}^{N_s} \Phi\!\left(\frac{T-E(\bm{x}_i)}{h}\right).
\end{equation}
Equation~\eqref{eq:sampled_Jsoft} is the value at $T$ of a Gaussian kernel estimate of the CDF of the sampled energies~\cite{nadaraya1964distribution,azzalini1981kernel,silverman1986density}. Here, the kernel defines a smooth score and is not used to estimate a density. The energy spectrum remains discrete, and $h$ is fixed rather than chosen by a density-estimation rule. For fixed $T$ and $h$, the score does not depend on the variational parameters, so that the objective depends on $\bm\theta$ only through the Born-rule probabilities.

\begin{figure}[tbp]
  \centering
  \subfloat[Standard]{\includegraphics[width=0.325\columnwidth]{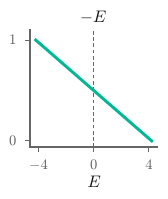}\label{fig:scores_a}}\hfill
  \subfloat[CVaR]{\includegraphics[width=0.325\columnwidth]{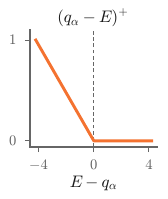}\label{fig:scores_b}}\hfill
  \subfloat[CAT]{\includegraphics[width=0.325\columnwidth]{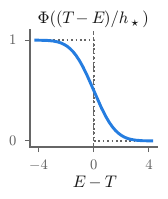}\label{fig:scores_c}}
  \caption{Score assigned to a single sample by the three objectives, as a function of its energy. (a) Standard QAOA uses the energy itself. (b) For a given quantile $q_\alpha$, CVaR-QAOA rewards a sample below the quantile in proportion to its distance from it. (c) CAT-QAOA uses the Gaussian CDF of Eq.~\eqref{eq:soft-score} with $h_\star=1.25$, shown with the hard indicator of Eq.~\eqref{eq:indicator} (dotted line). Each curve is scaled to the range from zero to one.}
  \label{fig:scores}
\end{figure}

The bandwidth interpolates between two limits. For $h\to0$, the score approaches the hard indicator of Eq.~\eqref{eq:indicator} at every level except $T$, where it remains $1/2$. For $h\to\infty$, $\Phi(z)\approx 1/2+z/\sqrt{2\pi}$, so that $\Jsoft\approx 1/2+(T-\bar{E})/(\sqrt{2\pi}\,h)$ and the objective becomes equivalent to the expectation value of standard QAOA. We fix
\begin{equation}\label{eq:bandwidth}
  h=h_\star=1.25
\end{equation}
for all problems, in the units of the cost function, whose levels are integers. Figure~\ref{fig:scores}\subref{fig:scores_c} shows the resulting score. This value replaces the sharp step of the hard indicator with a smooth one that extends over the neighboring levels. The level at the threshold receives the score 0.50, and the levels one unit below and above it receive 0.79 and 0.21. The levels just above the threshold therefore still contribute to the objective, while levels more than two units away contribute almost as under the hard indicator. Under the hard indicator, a parameter update changes the objective only when it moves probability across the threshold. Under the smooth score, an update that moves probability from the levels just above the threshold toward it already increases the objective. The optimization therefore raises the probability on the low-energy side continuously, rather than only when samples cross a sharp boundary.

\subsection{Quantile threshold}\label{sec:quantile}

A fixed threshold can fail in two ways. If $T$ is too high, $\Jsoft$ approaches one without inducing concentration on the low-energy region. If $T$ is too low, almost no probability mass lies near the threshold, and few samples contribute to the objective. CAT-QAOA therefore sets the threshold from the measurement samples. For a set $\mathcal{S}$ of sampled bitstrings and a tail fraction $f\in(0,1)$, we define the empirical $f$-quantile of the energy
\begin{equation}\label{eq:quantile}
  Q_f(\mathcal{S}) \coloneqq \min\Bigl\{\,t \;\Big|\; \frac{1}{|\mathcal{S}|}\sum_{\bm{x}\in\mathcal{S}}\mathbb{I}\bigl[E(\bm{x})\le t\bigr]\ge f\Bigr\},
\end{equation}
which is the lowest energy level reached by at least a fraction $f$ of the samples. The initial threshold is $T=Q_f(\mathcal{S}_0)$, where $\mathcal{S}_0$ contains the $N_0$ samples measured at the initial parameters. Afterwards, every $K_T$ updates the threshold is reset to
\begin{equation}\label{eq:threshold-update}
  T \leftarrow Q_f(\mathcal{S}_W),
\end{equation}
where $\mathcal{S}_W$ collects all samples measured during the previous $W$ updates. Between resets the threshold is fixed, so that all samples measured in this interval are scored with the same threshold. The threshold is computed from the samples of the previous updates and not from the samples that it scores. If the threshold were recomputed from the scored samples, about a fraction $f$ of them would lie at or below it for any parameters, so that the objective would no longer distinguish between parameter vectors.

This rule has four properties. First, it requires no additional measurements, because it reuses the samples already taken for the parameter updates. Second, it requires no prior knowledge of the optimal energy or of the energy range. The graph is used only to evaluate $E(\bm{x})$ of the sampled bitstrings. Third, the threshold follows the distribution. It never lies below the level that a fraction $f$ of the recent samples has reached, so that at least a fraction $f$ of these samples lies at or below it. When the ground-state probability exceeds $f$, the threshold reaches $E_0$, and the hard objective of Eq.~\eqref{eq:J-hard} then equals $\overlap$. Fourth, the threshold is stable. It is an order statistic of the samples in $\mathcal{S}_W$, so that a single low-energy sample does not move it, and it can move in both directions when the distribution changes.

The tail fraction is deliberately set to a small value. The threshold reaches $E_0$ only when at least a fraction $f$ of the recent samples are optimal. With a large $f$, the threshold remains above the optimal level for many updates, and its approach to $E_0$ is delayed. For this reason, we use $f\le0.2$ in all comparisons of this work, with $f=0.05$ as the default. The basis for this value is presented in Sec.~\ref{sec:shape} together with the behavior of the threshold.

The tail fraction $f$ corresponds to $\alpha$ in CVaR-QAOA~\cite{barkoutsos2020cvar}, and both methods refer to the same sample quantile. However, they differ in what they optimize. Figure~\ref{fig:scores} compares the score that each objective assigns to a single sample. CVaR-QAOA minimizes the mean energy of the samples below the quantile $q_\alpha$. For a given quantile, this tail mean equals $q_\alpha-\langle(q_\alpha-E)^{+}\rangle/\alpha$, where $(\cdot)^{+}$ denotes the positive part and the average runs over all samples~\cite{rockafellar2000optimization}. A sample below the quantile is thus rewarded in proportion to its distance from the quantile, and the estimate uses only $\lceil\alpha N_s\rceil$ samples. CAT-QAOA instead rewards every sample by the bounded score of Eq.~\eqref{eq:soft-score}. Samples below the threshold receive nearly the full score, and samples just above it receive a partial score.

Two consequences follow. First, when $\overlap$ exceeds $\alpha$, all samples in the tail are optimal and the CVaR objective equals $E_0$. In this region, it gives no further incentive to increase $\overlap$~\cite{barkoutsos2020cvar}. The objective of CAT-QAOA with $T=E_0$, in contrast, continues to increase with $\overlap$. Second, CAT-QAOA distinguishes less sharply between energy levels below the threshold, and it also rewards the levels just above it. Section~\ref{sec:classical} examines both consequences.

\subsection{Optimization}\label{sec:opt-loop}

Standard QAOA, CVaR-QAOA, and CAT-QAOA differ only in the objective function. Standard QAOA minimizes the sample mean of the energy, CVaR-QAOA minimizes the mean of the $\lceil\alpha N_s\rceil$ lowest sampled energies, and CAT-QAOA maximizes $\widehat{J}_{\mathrm{soft}}$ of Eq.~\eqref{eq:sampled_Jsoft}. All other steps are identical.

The exact gradient of each objective can be obtained with parameter-shift rules~\cite{mitarai2018circuit,schuld2019evaluating,wierichs2022general}. These rules require at least two circuit evaluations for each parameter, and more when one parameter is shared by many gates as in QAOA~\cite{wierichs2022general}. In contrast, the simultaneous perturbation stochastic approximation (SPSA)~\cite{spall1992,spall1998implementation,kandala2017hardware} requires two evaluations regardless of the number of parameters and is designed for noisy objective evaluations. We therefore use SPSA. At update $k$, a random direction $\bm\Delta_k\in\{-1,+1\}^{2p}$ is drawn, and the objective is estimated from $N_s$ samples at each of $\bm\theta_k\pm c_k\bm\Delta_k$, where $c_k$ is the perturbation size. We denote the two estimates by $\widehat{J}_k^{\pm}$, with the sign chosen so that every objective is maximized. The gradient estimate
\begin{equation}\label{eq:spsa}
\hat{\bm{g}}_k = \frac{\widehat{J}_k^{+}-\widehat{J}_k^{-}}{2c_k}\,\bm\Delta_k
\end{equation}
is passed to the Adam optimizer~\cite{kingma2015adam,wiedmann2023empirical}, which performs an ascent step with the learning rate $a_k$. Every update is applied, and the optimizer is never reset. After the training-shot budget $B$ is exhausted, the output $\bm\theta_{\mathrm{out}}$ is the average of the last $L$ saved parameter vectors, which reduces the shot-noise fluctuation of the last iterate~\cite{polyak1992averaging,dippon1997weighted,izmailov2018swa}. Appendix~\ref{app:settings} lists all settings.

\begin{figure}[tbp]
\begin{minipage}{\columnwidth}
\refstepcounter{catAlgorithm}
\label{alg:cat_qaoa}
\hrule\smallskip
\noindent\textbf{Algorithm \thecatAlgorithm.} CAT-QAOA with a quantile threshold
\par\smallskip\hrule\smallskip
\small
\begin{algorithmic}[1]
\Require Depth $p$, initial parameters $\bm\theta_0$, tail fraction $f$, bandwidth $h_\star$, samples per evaluation $N_s$, training-shot budget $B$, initial shots $N_0$, threshold interval $K_T$, window $W$, number of averaged vectors $L$
\Ensure Averaged output parameters $\bm\theta_{\mathrm{out}}$
\State Set $\bm\theta\leftarrow\bm\theta_0$, measure $N_0$ samples at $\bm\theta_0$ to form $\mathcal{S}_0$, and set $T\leftarrow Q_f(\mathcal{S}_0)$
\For{$k=1,\ldots,(B-N_0)/(2N_s)$}
  \If{$k>1$ and $K_T$ divides $k-1$}
    \State $T\leftarrow Q_f(\mathcal{S}_W)$ with the samples of the previous $W$ updates
  \EndIf
  \State Draw $\bm\Delta_k$ and measure $N_s$ samples at each of $\bm\theta\pm c_k\bm\Delta_k$
  \State Compute $\widehat{J}_k^{\pm}$ by Eq.~\eqref{eq:sampled_Jsoft} with the same $T$
  \State Compute $\hat{\bm{g}}_k$ by Eq.~\eqref{eq:spsa} and update $\bm\theta$ with Adam
  \State Save $\bm\theta$ at regular intervals
\EndFor
\State \Return $\bm\theta_{\mathrm{out}}$, the average of the last $L$ saved vectors
\end{algorithmic}
\smallskip\hrule
\end{minipage}
\end{figure}

Algorithm~\ref{alg:cat_qaoa} summarizes the procedure. CAT-QAOA has four settings of its own, which are $f$, $h_\star$, $K_T$, and $W$. The tail fraction $f$ corresponds to $\alpha$ of CVaR-QAOA. The other three were fixed for all problems in this work. All remaining settings belong to the optimizer and are shared by the three methods.

\section{Classical Simulations}\label{sec:classical}

In Sec.~\ref{sec:method}, we described how CAT-QAOA sets its objective and its threshold from the measurement samples. In this section, we compare CAT-QAOA with standard QAOA and CVaR-QAOA in classical simulations. Section~\ref{sec:setup} describes the problems and settings. Sections~\ref{sec:lattice} and~\ref{sec:r3r} present the results for the Hardware Grid problems and the random 3-regular graphs. Section~\ref{sec:shape} examines the behavior of the threshold. Section~\ref{sec:classes} compares CAT-QAOA with CVaR-QAOA over the tail fraction.

\subsection{Problems and settings}\label{sec:setup}

\begin{table*}[tbp]
\centering\footnotesize
\caption{Mean optimal-solution probability $\overlap$ (\%) for each problem class and size. For each graph, $\overlap$ is averaged over 10 seeds, and the table lists the mean over the graphs. The highest value in each row is in bold.}
\label{tab:popt}
\begin{tabular}{@{}lcc*{11}{c}@{}}
\toprule
 & & & \multicolumn{3}{c}{CAT-QAOA, $f$} & \multicolumn{7}{c}{CVaR-QAOA, $\alpha$} & \\
\cmidrule(lr){4-6}\cmidrule(lr){7-13}
Problem class & $N$ & Graphs & 0.05 & 0.1 & 0.2 & 0.05 & 0.1 & 0.2 & 0.3 & 0.5 & 0.7 & 0.8 & Standard \\
\midrule
Hardware Grid & 16 & 5 & 26.8 & \textbf{27.8} & 26.6 & 17.3 & 20.4 & 24.7 & 26.0 & 26.6 & 24.5 & 25.5 & 23.3 \\
 & 20 & 5 & 18.8 & \textbf{20.6} & 19.9 & 13.0 & 15.3 & 18.8 & 20.3 & 18.7 & 19.5 & 19.1 & 17.6 \\
 & 24 & 5 & 11.0 & 11.3 & 10.8 & 7.7 & 10.8 & 10.5 & \textbf{11.8} & 10.3 & 8.7 & 8.4 & 8.4 \\
\addlinespace
Hardware Grid with field & 16 & 5 & 9.7 & 9.3 & 9.1 & 11.0 & \textbf{11.8} & 11.2 & 10.3 & 8.2 & 6.6 & 7.0 & 5.1 \\
 & 20 & 5 & 11.3 & 10.8 & 10.7 & 9.2 & 11.6 & \textbf{12.5} & 11.9 & 10.3 & 8.8 & 8.4 & 7.0 \\
 & 24 & 5 & 17.5 & 16.7 & 16.2 & 14.7 & 18.1 & 18.9 & \textbf{20.4} & 14.0 & 12.7 & 13.6 & 11.3 \\
\addlinespace
Random 3-regular & 12 & 10 & \textbf{73.5} & \textbf{73.5} & 71.7 & 32.7 & 42.6 & 52.2 & 61.6 & 68.0 & 67.7 & 67.8 & 63.6 \\
 & 18 & 10 & \textbf{37.9} & 36.2 & 34.4 & 22.8 & 27.0 & 33.0 & 32.7 & 30.2 & 29.1 & 28.1 & 27.6 \\
 & 24 & 10 & \textbf{31.5} & 30.9 & 30.3 & 20.3 & 22.6 & 25.4 & 26.0 & 25.9 & 24.4 & 23.6 & 21.5 \\
\bottomrule
\end{tabular}

\end{table*}

We use three problem classes, each at three sizes. The first class consists of Hardware Grid problems~\cite{harrigan2021planar}. These are Ising spin glasses on a square lattice of $4\times4$, $4\times5$, or $4\times6$ qubits, in which every edge carries a fixed random coupling $s_{ij}=\pm1$. A plaquette with an odd number of negative edges cannot satisfy all of its edges, so that these instances are frustrated. Hardware-native spin glasses of this kind match the hardware topology of superconducting processors, require no SWAP gates, and are widely used to benchmark QAOA on hardware~\cite{harrigan2021planar,pelofske2024wholechip,barron2024provable}. The second class adds the field term of Eq.~\eqref{eq:cost} to the same couplings, which removes the global spin-flip symmetry. Two-dimensional Ising spin glasses in a field are NP-hard in general~\cite{barahona1982computational}. The third class is MaxCut on random 3-regular graphs with $N=12$, $18$, and $24$ vertices. MaxCut remains NP-hard on 3-regular graphs~\cite{berman1999tighter}, and these graphs are a standard benchmark for QAOA~\cite{farhi2014quantum,zhou2020qaoa,harrigan2021planar}.

Each of the two Hardware Grid classes contains five graphs for each size, and the class of 3-regular graphs contains ten. This gives 60 graphs in total. Since the optimal-solution probability depends on the size of the problem, all results are reported separately for each class and size. We refer to one class at one size as a case, so that there are nine cases. We chose these sizes so that every instance can be solved exactly by enumeration. The optimal solutions are then known, and each method is assessed directly by the probability with which it samples them. The optimal value $\Cstar$ and the set $X_{\mathrm{opt}}$ are used only for this evaluation and are never provided to the optimizer.

All simulations use $p=12$ and random initial angles. The objective is evaluated with finite-shot samples drawn from a noise-free statevector simulation. Every run performs $2200$ updates with two evaluations of $N_s=500$ shots each, so that all methods use the same $2.2$ million training shots. Each graph is run with 10 random seeds. A seed fixes the initial parameters, the SPSA directions, and the sampling random numbers for all methods, so that the methods can be compared seed by seed. CAT-QAOA is run with $f=0.05$, $0.1$, and $0.2$. It is compared with CVaR-QAOA and with standard QAOA, which corresponds to $\alpha=1$. For CVaR-QAOA, we use seven values of $\alpha$ that cover the range from $0.05$ to $0.8$. These values are $\alpha=0.05$, $0.1$, $0.2$, $0.3$, $0.5$, $0.7$, and $0.8$.

The main metric is $\overlap$ of Eq.~\eqref{eq:overlap-def}, computed exactly from the statevector at $\bm\theta_{\mathrm{out}}$ and averaged over the seeds for each graph. The value of a case is the mean over its graphs. Differences between two methods are computed for each graph and averaged over the graphs of a case. With five graphs for each size in the two Hardware Grid classes, the mean of a case depends considerably on the individual graphs. We therefore also report the number of graphs on which one method is higher than another.

\subsection{Hardware Grid problems}\label{sec:lattice}

Table~\ref{tab:popt} lists the mean $\overlap$ of all settings in the nine cases. On the Hardware Grid problems without a field, CAT-QAOA is higher than standard QAOA for every size. With $f=0.05$, its $\overlap$ is 26.8\%, 18.8\%, and 11.0\% for $N=16$, $20$, and $24$, compared with 23.3\%, 17.6\%, and 8.4\% for standard QAOA, and CAT-QAOA is higher on 12 of the 15 graphs. CVaR-QAOA is a strong baseline on these problems. With its best $\alpha$, which is $0.5$ for $N=16$ and $0.3$ for $N=20$ and $24$, its $\overlap$ is 26.6\%, 20.3\%, and 11.8\%. These values differ from those of CAT-QAOA with $f=0.05$ by at most 1.5 percentage points. Thus, CAT-QAOA is comparable to CVaR-QAOA with its best $\alpha$ on these problems.

With a field, the difference from standard QAOA is larger. The $\overlap$ of CAT-QAOA with $f=0.05$ is 9.7\%, 11.3\%, and 17.5\% for $N=16$, $20$, and $24$, compared with 5.1\%, 7.0\%, and 11.3\% for standard QAOA, and CAT-QAOA is higher on 13 of the 15 graphs. Here $\overlap$ does not decrease with $N$, which reflects the differences between the individual instances of each size. In this class, however, CVaR-QAOA has the higher $\overlap$. With its best $\alpha$, which is $0.1$, $0.2$, and $0.3$ for these sizes, its $\overlap$ is 11.8\%, 12.5\%, and 20.4\%. CAT-QAOA with $f=0.05$ is lower by 2.1, 1.2, and 2.9 percentage points.

For $N=16$ and $24$, the lower mean of CAT-QAOA comes from one instance of each size. On these two instances, the state with all qubits in $\ket{0}$ satisfies every field term and has the cost $\Cstar-1$. CAT-QAOA with $f=0.05$ and standard QAOA assign 93--99\% of the probability to this level and almost none to the optimal solutions. CVaR-QAOA with $\alpha\ge0.7$ behaves in the same way. For CAT-QAOA, the cause is the partial score that Eq.~\eqref{eq:soft-score} assigns to the level next to the threshold, which is the second consequence noted in Sec.~\ref{sec:quantile}. CVaR-QAOA with $\alpha\le0.2$ uses only the samples in its tail and has a $\overlap$ of 12--27\% on these two instances. On the other four graphs of each size, CAT-QAOA with $f=0.05$ has the highest mean of all settings. Its mean is 11.9\% and 21.4\%, compared with at most 10.9\% and 20.0\% for CVaR-QAOA. For $N=20$, no instance of this kind occurs, and CAT-QAOA is 1.2 percentage points below the best-$\alpha$ result.

CAT-QAOA also increases the probability of sampling a solution close to the optimum. We estimate the probability $P(C\ge\Cstar-1)$ of sampling a cost within one unit of the optimum from $8000$ samples at $\bm\theta_{\mathrm{out}}$. With a field, it is 48.7\%, 30.1\%, and 48.8\% for CAT-QAOA with $f=0.05$, compared with 41.6\%, 23.0\%, and 43.9\% for standard QAOA. For CVaR-QAOA, it is at most 44.7\%, 30.3\%, and 44.8\%. Figure~\ref{fig:lattice_graphs} in Appendix~\ref{app:additional} shows $\overlap$ of every setting on each graph of the two classes.

\subsection{Random 3-regular graphs}\label{sec:r3r}

\begin{figure*}[tbp]
  \centering
  \includegraphics[width=0.985\textwidth]{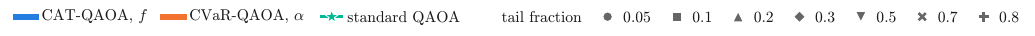}\\[2pt]
  \subfloat[Ten graphs]{\includegraphics[width=0.59\textwidth]{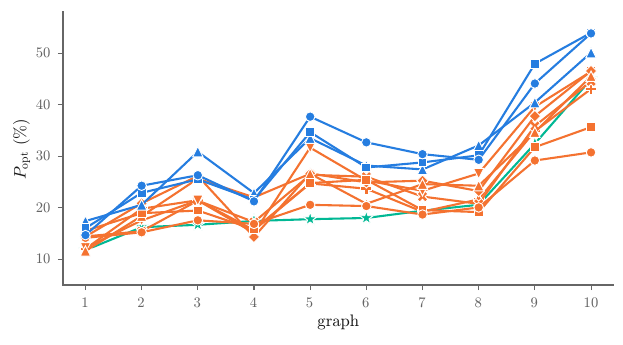}\label{fig:r3r_a}}\hfill
  \subfloat[During the optimization]{\includegraphics[width=0.39\textwidth]{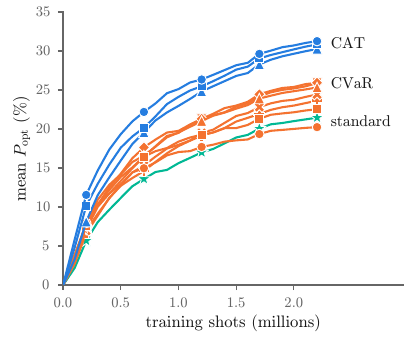}\label{fig:r3r_b}}
  \caption{Random 3-regular graphs with $N=24$. Colors denote the method, and marker shapes denote the tail fraction. (a) Seed-averaged $\overlap$ of every setting on each of the ten graphs. The graphs are arranged in increasing order of $\overlap$ of standard QAOA. (b) Mean $\overlap$ of the 100 runs during the optimization. The number of runs is the number of graphs multiplied by the number of seeds, which is $10\times10$ here.}
  \label{fig:r3r}
\end{figure*}

On the random 3-regular graphs, Table~\ref{tab:popt} shows that a CAT-QAOA setting has the highest $\overlap$ for every $N$. For $N=12$, $18$, and $24$, CAT-QAOA with $f=0.05$ has a mean $\overlap$ of 73.5\%, 37.9\%, and 31.5\%. Standard QAOA has 63.6\%, 27.6\%, and 21.5\%, and the CVaR setting with the highest mean has 68.0\%, 33.0\%, and 26.0\%. CAT-QAOA with $f=0.05$ is higher than standard QAOA on 8 of the 10 graphs for $N=12$ and on all graphs for $N=18$ and $24$.

Figure~\ref{fig:r3r}\subref{fig:r3r_a} shows the ten graphs with $N=24$. A CAT-QAOA setting has the highest $\overlap$ on every graph, and CAT-QAOA with $f=0.05$ is higher than all CVaR settings on eight of them. On the other two graphs, the highest CVaR setting exceeds it by less than one percentage point. All three CAT-QAOA settings are higher than standard QAOA on all ten graphs. On average, CAT-QAOA with $f=0.05$ is higher than standard QAOA by 9.9 percentage points and higher than CVaR-QAOA by 5.4 to 11.1 percentage points, depending on $\alpha$. The means of the three values of $f$ are all higher than the mean of every CVaR setting. They lie within about one percentage point of each other, whereas the same three values of $\alpha$ give means that differ by about five percentage points. On these graphs, CAT-QAOA is thus more robust to the choice of the tail fraction than CVaR-QAOA.

Figure~\ref{fig:r3r}\subref{fig:r3r_b} shows $\overlap$ during the optimization. The three CAT-QAOA settings have a higher mean $\overlap$ than the other methods from the early part of the optimization. The difference persists to the end of the budget, where all curves are still rising. CAT-QAOA with $f=0.05$ reaches the final $\overlap$ of the best CVaR setting with about half of the training shots.

We attribute this advantage to the first consequence of Sec.~\ref{sec:quantile}. On these graphs, $\overlap$ grows from a few percent to several tens of percent during the optimization, so that no fixed $\alpha$ is suitable throughout. In CAT-QAOA, the threshold moves to the optimal level during the optimization, and the objective then rewards $\overlap$ directly. Section~\ref{sec:shape} examines this behavior.

\subsection{Behavior of the threshold}\label{sec:shape}

\begin{figure*}[tbp]
  \centering
  \includegraphics[width=0.985\textwidth]{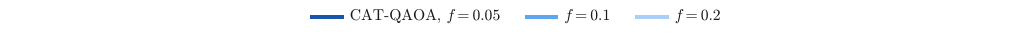}\\[2pt]
  \subfloat[Hardware Grid, $N=24$]{\includegraphics[width=0.325\textwidth]{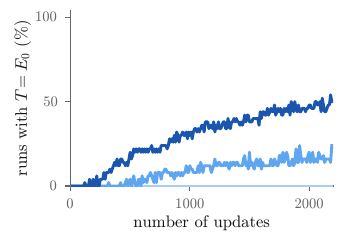}\label{fig:threshold_a}}\hfill
  \subfloat[Hardware Grid with field, $N=24$]{\includegraphics[width=0.325\textwidth]{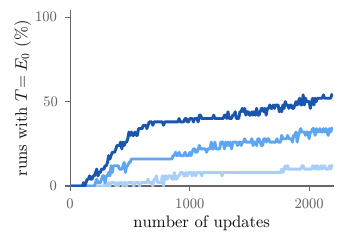}\label{fig:threshold_b}}\hfill
  \subfloat[3-regular, $N=24$]{\includegraphics[width=0.325\textwidth]{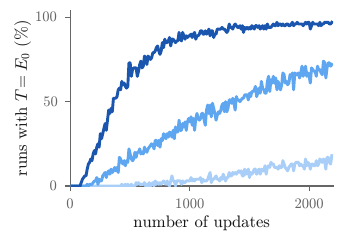}\label{fig:threshold_c}}
  \caption{Fraction of the runs whose threshold equals the optimal level $E_0$ at each update, for CAT-QAOA with $f=0.05$, $0.1$, and $0.2$. There are 50 runs in (a) and (b) and 100 runs in (c). The largest size of each class is shown. (a) Hardware Grid problems with $N=24$. (b) Hardware Grid problems with a field and $N=24$. (c) Random 3-regular graphs with $N=24$.}
  \label{fig:threshold}
\end{figure*}

Section~\ref{sec:r3r} attributed the advantage of CAT-QAOA on the 3-regular graphs to a threshold that reaches the optimal level. Figure~\ref{fig:threshold} examines this behavior for the largest size of each class, $N=24$. It shows, at each update, the fraction of the runs whose threshold equals $E_0$.

The threshold starts far above the optimal level. With $f=0.05$, the initial threshold lies on average 8.2, 12.1, and 9.0 units above $E_0$ for the Hardware Grid problems, those with a field, and the 3-regular graphs. The threshold then moves toward $E_0$ without any prior knowledge of the optimal energy.

Figure~\ref{fig:threshold}\subref{fig:threshold_c} shows that the threshold reaches $E_0$ early on the 3-regular graphs. With $f=0.05$, the fraction of the runs with $T=E_0$ rises steeply in the early part of the optimization and includes nearly all runs at the end. In most runs, the objective therefore has its threshold at the optimal level for more than half of the optimization and rewards $\overlap$ directly during this time. This agrees with Fig.~\ref{fig:r3r}\subref{fig:r3r_b}, in which CAT-QAOA has a higher $\overlap$ than the other methods from the early part of the optimization. For $N=12$ and $18$, the threshold equals $E_0$ at the end in all runs.

Figures~\ref{fig:threshold}\subref{fig:threshold_a} and~\ref{fig:threshold}\subref{fig:threshold_b} show a slower approach on the two Hardware Grid classes. With $f=0.05$, the fraction of the runs with $T=E_0$ stays well below that of the 3-regular graphs during the entire optimization and reaches only about one half at the end. The threshold reaches $E_0$ only when at least a fraction $f$ of the recent samples are optimal, so that $\overlap$ remains low in the runs in which it does not. On these two classes, the objective thus rewards $\overlap$ directly in fewer runs and for a shorter part of the optimization. This is consistent with Sec.~\ref{sec:lattice}, where CAT-QAOA has no clear advantage over CVaR-QAOA with its best $\alpha$.

Figure~\ref{fig:threshold}\subref{fig:threshold_b} also explains the lower result of CAT-QAOA with a field. There, the curve rises mainly in the early part of the optimization and increases only slowly afterwards. The runs thus separate early into two groups. In the runs whose threshold reaches $E_0$, $\overlap$ becomes high. In the other runs, the threshold stays above $E_0$ until the end. The objective then continues to reward the levels above the optimal one, which is the second consequence noted in Sec.~\ref{sec:quantile}. In these runs, $\overlap$ remains at a few percent and lowers the mean of this class. Nearly all runs of the instance with $N=24$ discussed in Sec.~\ref{sec:lattice} belong to this second group.

A larger $f$ delays the approach further. In Figs.~\ref{fig:threshold}\subref{fig:threshold_a}--\ref{fig:threshold}\subref{fig:threshold_c}, the fraction of the runs with $T=E_0$ is lower for a larger $f$ during the entire optimization. With $f=0.05$, the threshold reaches the optimal level earliest and in the largest number of runs for all three classes, so that the objective rewards $\overlap$ directly for the longest part of the optimization. This is the behavior intended by the small tail fraction of Sec.~\ref{sec:quantile}, and it supports the default value $f=0.05$. Nevertheless, Table~\ref{tab:popt} shows that $\overlap$ changes little between the three values of $f$. We attribute this to the smooth score. When the threshold lies one level above $E_0$, the optimal level still receives the score 0.79, and the objective increases with $\overlap$.

The threshold is also stable. With $f=0.05$, an average of 24, 19, and 21 of the 219 resets change the threshold in the three cases. Of these, 8, 5, and 7 move the threshold toward higher energy. The fraction of the recent samples at or below the threshold is at least $f$ by construction and averages 0.09 to 0.17. The threshold therefore does not move into a region without samples.

\subsection{Comparison with CVaR-QAOA}\label{sec:classes}

\begin{figure*}[tbp]
  \centering
  \includegraphics[width=0.985\textwidth]{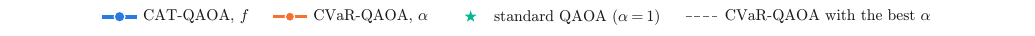}\\[2pt]
  \subfloat[Hardware Grid, $N=16$]{\includegraphics[width=0.325\textwidth]{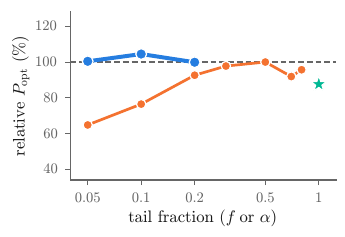}\label{fig:tail_a}}\hfill
  \subfloat[Hardware Grid, $N=20$]{\includegraphics[width=0.325\textwidth]{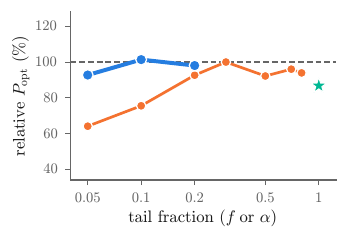}\label{fig:tail_b}}\hfill
  \subfloat[Hardware Grid, $N=24$]{\includegraphics[width=0.325\textwidth]{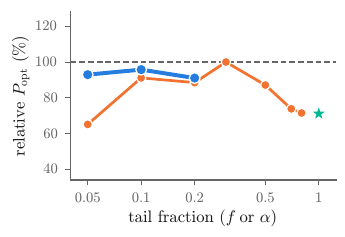}\label{fig:tail_c}}\\
  \subfloat[Hardware Grid with field, $N=16$]{\includegraphics[width=0.325\textwidth]{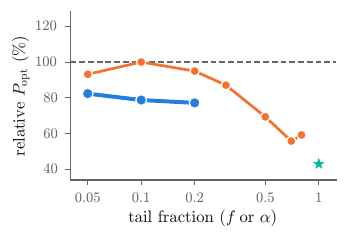}\label{fig:tail_d}}\hfill
  \subfloat[Hardware Grid with field, $N=20$]{\includegraphics[width=0.325\textwidth]{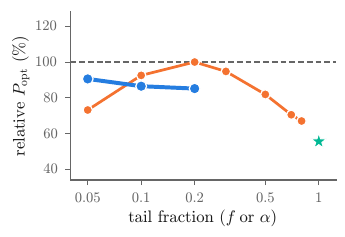}\label{fig:tail_e}}\hfill
  \subfloat[Hardware Grid with field, $N=24$]{\includegraphics[width=0.325\textwidth]{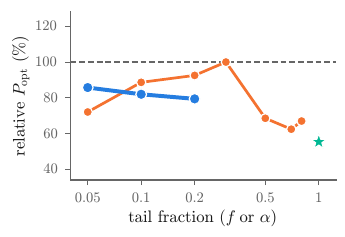}\label{fig:tail_f}}\\
  \subfloat[3-regular, $N=12$]{\includegraphics[width=0.325\textwidth]{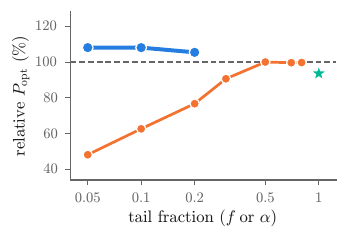}\label{fig:tail_g}}\hfill
  \subfloat[3-regular, $N=18$]{\includegraphics[width=0.325\textwidth]{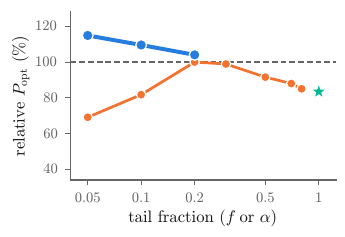}\label{fig:tail_h}}\hfill
  \subfloat[3-regular, $N=24$]{\includegraphics[width=0.325\textwidth]{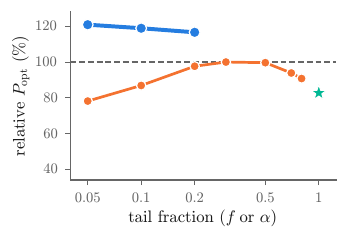}\label{fig:tail_i}}
  \caption{Optimal-solution probability as a function of the tail fraction. The mean $\overlap$ is shown relative to that of CVaR-QAOA with the best $\alpha$ of the same class and size (dashed line). (a)--(c) Hardware Grid problems with $N=16$, $20$, and $24$. (d)--(f) Hardware Grid problems with a field. (g)--(i) Random 3-regular graphs with $N=12$, $18$, and $24$. Standard QAOA corresponds to $\alpha=1$. The mean $\overlap$ of each setting is listed in Table~\ref{tab:popt}.}
  \label{fig:tail}
\end{figure*}

Sections~\ref{sec:lattice} and~\ref{sec:r3r} compared the methods within each problem class. In this section, we compare CAT-QAOA with CVaR-QAOA over the tail fraction, which is the hyperparameter that the two methods share.

CVaR-QAOA is a strong baseline. With the best $\alpha$ of each case, its $\overlap$ is up to 2.33 times that of standard QAOA. However, Fig.~\ref{fig:tail} shows that this best $\alpha$ is not the same for all problems. On the Hardware Grid problems, it is $\alpha=0.5$, $0.3$, and $0.3$ for $N=16$, $20$, and $24$. With a field, it is $\alpha=0.1$, $0.2$, and $0.3$, so that it changes with the size within one class. On the 3-regular graphs, it is $\alpha=0.5$, $0.2$, and $0.3$ for $N=12$, $18$, and $24$. The result also changes considerably with $\alpha$. On the 3-regular graphs with $N=12$, $\overlap$ falls from 68.0\% at $\alpha=0.5$ to 32.7\% at $\alpha=0.05$. There, $\alpha=0.2$ gives 52.2\%, which is lower than standard QAOA (63.6\%), although the same $\alpha$ is the best one for $N=18$. With a field and $N=16$, $\overlap$ falls from 11.8\% at $\alpha=0.1$ to 6.6\% at $\alpha=0.7$. A suitable $\alpha$ is therefore identified only after the optimization, by scanning it.

Figure~\ref{fig:tail} shows the $\overlap$ of all settings relative to this best-$\alpha$ result. CAT-QAOA with the single fixed value $f=0.05$ reaches 93--100\% of it on the Hardware Grid problems and 82--91\% on those with a field. On the 3-regular graphs with $N=12$, $18$, and $24$, it reaches 108\%, 115\%, and 121\%, so that the ratio increases with $N$ over the sizes tested. Relative to CVaR-QAOA with its best $\alpha$, CAT-QAOA is thus comparable on the Hardware Grid problems, lower with a field, and higher on the 3-regular graphs. It reaches these values without a selection of the tail fraction after the optimization.

CAT-QAOA is more robust to the choice of the tail fraction than CVaR-QAOA. Within a case, its $\overlap$ differs by at most 3.6 percentage points between $f=0.05$, $0.1$, and $0.2$. For CVaR-QAOA, the same three tail fractions give values that differ by up to 19.4 percentage points within a case, which occurs for the 3-regular graphs with $N=12$. The variation is smaller for CAT-QAOA in all nine cases.

The tail fraction has a different role in the two methods. In CVaR-QAOA, $\alpha$ defines the objective during the entire optimization. In CAT-QAOA, $f$ sets the position of the threshold, and Fig.~\ref{fig:threshold} shows that the threshold moves toward the optimal level as the optimization proceeds. We attribute the weaker dependence of CAT-QAOA on its tail fraction to this difference.

Figure~\ref{fig:tail} uses the best $\alpha$ of each case for CVaR-QAOA. We also considered a stronger selection, in which the best $\alpha$ is chosen for each individual graph from the final results. Table~\ref{tab:diff} in Appendix~\ref{app:additional} lists the differences. Against this selection, CAT-QAOA with $f=0.05$ is lower by 0.3 to 4.7 percentage points on the two Hardware Grid classes. On the 3-regular graphs, it remains higher by 2.5, 3.5, and 3.4 percentage points for $N=12$, $18$, and $24$. We also selected $\alpha$ from one half of the seeds and compared the methods on the other half. CAT-QAOA then differs by $-2.5$ to $+1.3$ percentage points on the two Hardware Grid classes and is higher by 4.1 to 7.0 percentage points on the 3-regular graphs. Scanning $\alpha$ over the seven values tested here multiplies the number of shots accordingly, whereas CAT-QAOA requires a single run.

We deliberately restricted $f$ to small values. This choice is independent of the problem and follows naturally from the threshold update of the method. As explained in Sec.~\ref{sec:quantile}, a large $f$ delays the approach of the threshold to the optimal level, which Fig.~\ref{fig:threshold} confirms. A wider scan on subsets of the 3-regular graphs is consistent with this choice. Table~\ref{tab:wide} in Appendix~\ref{app:additional} lists its results. There, $\overlap$ stays within 4 percentage points for $f$ between $0.02$ and $0.2$ and decreases for larger $f$.

\section{Quantum Experiments}\label{sec:hardware_experiments}

In Sec.~\ref{sec:classical}, we compared the methods in noise-free simulations. In this section, we run CAT-QAOA and the baselines on a superconducting quantum processor. Section~\ref{sec:hw_setup} describes the problems and settings, and Sec.~\ref{sec:hw_results} presents the results.

\subsection{Problems and settings}\label{sec:hw_setup}

We ran the same procedure on \texttt{ibm\_yonsei}, an IBM Quantum Nighthawk r2 processor with 120 qubits on a square lattice~\cite{ibm2026nighthawk}. We use three problem classes with $N=48$ ($6\times8$) and $N=80$ ($8\times10$) qubits, with five graphs for each class and size. The first two classes are the Hardware Grid problems without and with the field. They match the hardware topology, so that no SWAP gates are needed. The third class is MaxCut on 3-regular graphs that fit the lattice. In these graphs, 60 of the 72 edges for $N=48$ and 100 of the 120 edges for $N=80$ connect adjacent qubits, and the other edges are diagonals of a plaquette. Figure~\ref{fig:hw_graphs} in Appendix~\ref{app:additional} shows these graphs. The $ZZ$ rotation of a diagonal edge is applied through a qubit adjacent to both of its ends, with six CZ gates and without changing the position of any qubit. Unlike the random 3-regular graphs of Sec.~\ref{sec:classical}, these graphs contain only edges between nearby qubits.

The depth was deliberately set to $p=3$. At this depth, the circuits of both Hardware Grid classes contain 492 CZ gates for $N=48$ and 852 for $N=80$, at a two-qubit depth of 24. The circuits of the 3-regular graphs contain 576 and 960 CZ gates, at a two-qubit depth of 42. These circuits remain within the depth that the current device executes reliably. Each graph was run with one seed. The two Hardware Grid classes were run with eight methods. These are CAT-QAOA with $f=0.05$ and $0.1$, CVaR-QAOA with $\alpha=0.2$, $0.3$, $0.5$, $0.7$, and $0.8$, and standard QAOA. The 3-regular graphs were run with the same methods and with CVaR-QAOA with $\alpha=0.05$ and $0.1$, which gives 260 runs in total. The threshold rule, the optimizer, and the training budget are those of the classical simulations, and each run ends with $131{,}072$ final samples. Dynamical decoupling~\cite{viola1998dynamical} and twirling of gates and measurements~\cite{wallman2016noise,vandenberg2022model} were applied to all methods. The optimal values $\Cstar$ were computed classically and are used only for evaluation.

Since $\overlap$ cannot be estimated reliably at these sizes, the metrics are computed from the final samples. The first metric is the approximation ratio~\cite{harrigan2021planar}, for which we use $(\langle C\rangle-M/2)/(\Cstar-M/2)$. Here $\langle C\rangle$ is the mean cost of the final samples, and $M$ is the number of terms of the cost function. This quantity is the ratio of the mean Ising energy of Eq.~\eqref{eq:ising} to its minimum, so that random guessing gives zero and the optimal solutions give one. The main metric, which we fixed before the experiment, is the fraction of final samples at or above a reference value. For each graph, the reference value is the highest cost reached by at least 5\% of the pooled final samples of all methods. Appendix~\ref{app:additional} lists two further metrics of the low-energy tail, which are the mean of the best 5\% of the samples and the expected best of $1000$ samples.

\subsection{Results}\label{sec:hw_results}

\begin{table*}[tbp]
\centering\footnotesize
\caption{Hardware results on \texttt{ibm\_yonsei} at $p=3$ for each problem class and size, averaged over the five graphs. The highest value in each row is in bold. A dash indicates a setting that was not run in the same session as the other methods.}
\label{tab:hardware}
\begin{tabular}{@{}lc@{\hspace{1.2em}}cccccccccc@{}}
\toprule
 & & \multicolumn{2}{c}{CAT-QAOA, $f$} & \multicolumn{7}{c}{CVaR-QAOA, $\alpha$} & \\
\cmidrule(lr){3-4}\cmidrule(lr){5-11}
Metric and problem class & $N$ & 0.05 & 0.1 & 0.05 & 0.1 & 0.2 & 0.3 & 0.5 & 0.7 & 0.8 & Standard \\
\midrule
\multicolumn{12}{@{}l}{Approximation ratio (\%)} \\
\quad Hardware Grid & 48 & 34.27 & 41.12 & -- & -- & 40.86 & \textbf{41.96} & 39.41 & 34.25 & 34.31 & 39.42 \\
\quad  & 80 & 32.77 & 32.90 & -- & -- & \textbf{36.35} & 32.79 & 33.00 & 33.01 & 33.04 & 33.00 \\
\quad Hardware Grid with field & 48 & 45.28 & \textbf{47.95} & -- & -- & 45.13 & 39.40 & 45.32 & 36.92 & 46.43 & 43.72 \\
\quad  & 80 & 39.05 & 39.60 & -- & -- & 32.98 & 39.84 & 39.95 & 40.15 & \textbf{41.06} & 40.07 \\
\quad 3-regular & 48 & 40.06 & 39.97 & 39.60 & 39.97 & 40.09 & 40.10 & 40.17 & 40.27 & 40.33 & \textbf{40.37} \\
\quad  & 80 & 41.62 & 41.68 & 41.42 & 41.67 & 41.73 & 41.79 & 41.82 & 41.85 & \textbf{41.95} & 41.93 \\
\addlinespace
\multicolumn{12}{@{}l}{Fraction of the final samples at or above the reference value (\%)} \\
\quad Hardware Grid & 48 & 5.46 & 8.36 & -- & -- & 7.58 & \textbf{9.22} & 5.68 & 5.00 & 4.96 & 5.65 \\
\quad  & 80 & 5.51 & 5.54 & -- & -- & \textbf{12.04} & 5.55 & 5.54 & 5.50 & 5.55 & 5.42 \\
\quad Hardware Grid with field & 48 & 7.14 & \textbf{10.87} & -- & -- & 6.83 & 5.32 & 6.91 & 5.22 & 7.17 & 5.70 \\
\quad  & 80 & 5.26 & 5.58 & -- & -- & 4.12 & 5.74 & 5.89 & 6.13 & \textbf{7.50} & 5.74 \\
\quad 3-regular & 48 & 6.41 & 6.40 & 6.35 & 6.49 & \textbf{6.51} & 6.41 & 6.48 & 6.49 & 6.50 & 6.41 \\
\quad  & 80 & 6.21 & 6.19 & 6.14 & 6.28 & 6.29 & 6.28 & \textbf{6.36} & 6.27 & 6.33 & 6.28 \\
\bottomrule
\end{tabular}

\end{table*}

\begin{figure*}[tbp]
  \centering
  \includegraphics[width=0.985\textwidth]{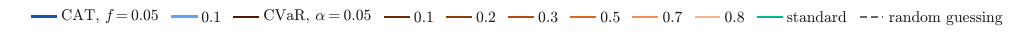}\\[2pt]
  \subfloat[Hardware Grid, $N=48$]{\includegraphics[width=0.325\textwidth]{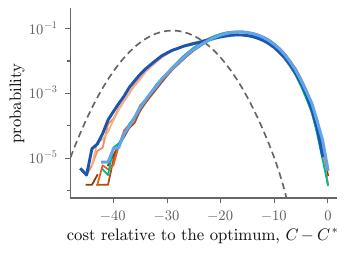}\label{fig:hwd_a}}\hfill
  \subfloat[Hardware Grid with field, $N=48$]{\includegraphics[width=0.325\textwidth]{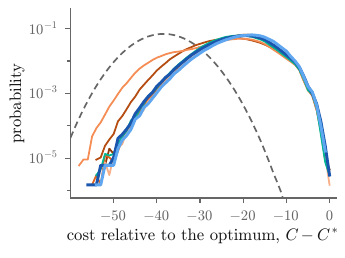}\label{fig:hwd_b}}\hfill
  \subfloat[3-regular, $N=48$]{\includegraphics[width=0.325\textwidth]{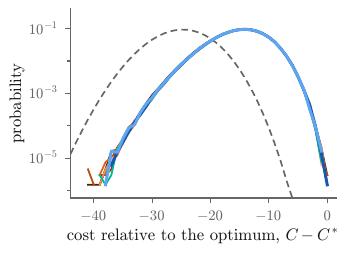}\label{fig:hwd_c}}\\
  \subfloat[Hardware Grid, $N=80$]{\includegraphics[width=0.325\textwidth]{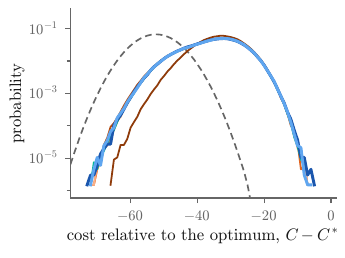}\label{fig:hwd_d}}\hfill
  \subfloat[Hardware Grid with field, $N=80$]{\includegraphics[width=0.325\textwidth]{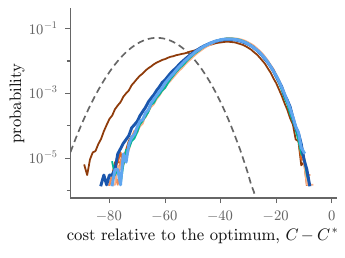}\label{fig:hwd_e}}\hfill
  \subfloat[3-regular, $N=80$]{\includegraphics[width=0.325\textwidth]{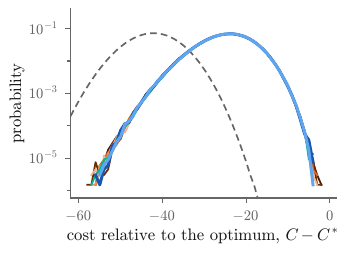}\label{fig:hwd_f}}
  \caption{Distribution of the cost of the final samples on \texttt{ibm\_yonsei} at $p=3$, averaged over the five graphs of each problem class and size. (a)--(c) $N=48$. (d)--(f) $N=80$. The dashed line shows random guessing. For the 3-regular graphs, CVaR-QAOA with $\alpha=0.05$ and $0.1$ was run together with the other methods. The separation of the curves on the low-cost side for the two Hardware Grid classes comes from single runs in which the optimization stagnated, which occurred for several methods.}
  \label{fig:hardware_dist}
\end{figure*}

\begin{figure*}[tbp]
  \centering
  \includegraphics[width=0.985\textwidth]{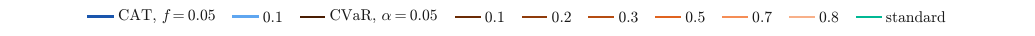}\\[2pt]
  \subfloat[Hardware Grid, $N=48$]{\includegraphics[width=0.325\textwidth]{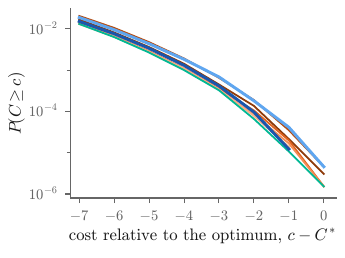}\label{fig:hw_a}}\hfill
  \subfloat[Hardware Grid with field, $N=48$]{\includegraphics[width=0.325\textwidth]{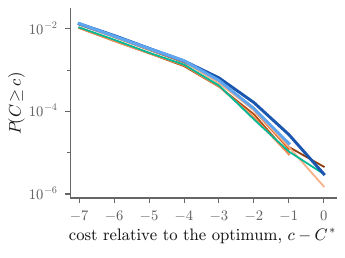}\label{fig:hw_b}}\hfill
  \subfloat[3-regular, $N=48$]{\includegraphics[width=0.325\textwidth]{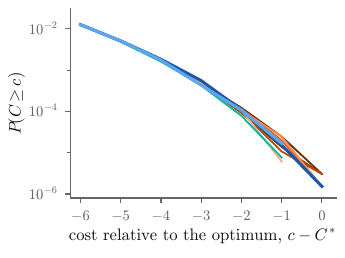}\label{fig:hw_c}}\\
  \subfloat[Hardware Grid, $N=80$]{\includegraphics[width=0.325\textwidth]{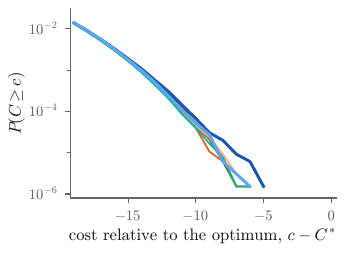}\label{fig:hw_d}}\hfill
  \subfloat[Hardware Grid with field, $N=80$]{\includegraphics[width=0.325\textwidth]{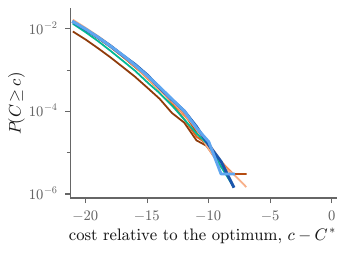}\label{fig:hw_e}}\hfill
  \subfloat[3-regular, $N=80$]{\includegraphics[width=0.325\textwidth]{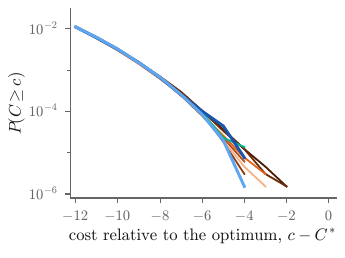}\label{fig:hw_f}}
  \caption{Low-energy tail of the final samples on \texttt{ibm\_yonsei} at $p=3$. This figure enlarges the high-cost end of the distributions in Fig.~\ref{fig:hardware_dist}. The curves show the fraction of the final samples with a cost of at least $c$, averaged over the five graphs of the problem class and size. (a)--(c) $N=48$. (d)--(f) $N=80$. The horizontal axis begins at the highest cost that at least 1\% of the samples of standard QAOA reach. For the 3-regular graphs, CVaR-QAOA with $\alpha=0.05$ and $0.1$ was run together with the other methods.}
  \label{fig:hardware}
\end{figure*}

Table~\ref{tab:hardware} lists the two metrics for each problem class and size. We first verify that the optimization progresses on the hardware. If noise dominated the circuits, the final samples would be indistinguishable from random guessing, and a comparison of the methods would not be meaningful. The optimization of CAT-QAOA progresses on up to 80 qubits for all three classes. The approximation ratio, which is zero for random guessing, reaches between 33\% and 48\%, and the distribution of the final samples lies far from that of random guessing. Figure~\ref{fig:hardware_dist} shows these distributions together with that of random guessing. On the 48-qubit problems, optimal solutions appear among the final samples. Over the runs of all methods, this occurs in 13 of the 80 runs on the two Hardware Grid classes and in 9 of the 50 runs on the 3-regular graphs. On the 80-qubit problems, the best sample of a run lies a median of 9 to 10 units below $\Cstar$ on the two Hardware Grid classes. On the 3-regular graphs, it lies 6 units below $\Cstar$.

For a given graph, most runs end at nearly the same value regardless of the method. Of the 260 runs, 90\% lie within one percentage point of the median approximation ratio of their graph. On the 3-regular graphs, all runs do. The runs that deviate occur on the two Hardware Grid classes, in both directions and for almost every method. With one seed for each graph, they cannot be attributed to the methods. Since each row of Table~\ref{tab:hardware} is a mean over five graphs, a single such run changes it considerably. For $N=48$ without a field, the optimization of CAT-QAOA with $f=0.05$ and of CVaR-QAOA with $\alpha=0.7$ and $0.8$ stagnated on the same graph. As a result, these three means are lower by about five percentage points. For $N=80$ without a field, seven of the eight methods ended near 14\% on one graph, and only CVaR-QAOA with $\alpha=0.2$ reached 31\%.

On the two Hardware Grid classes, which contain 20 graphs in total, the main metric of CAT-QAOA with $f=0.05$ and $0.1$ is higher than that of standard QAOA on 14 and 16 graphs. For $N=48$, CAT-QAOA with $f=0.1$ has the highest main metric with a field and the second highest without a field, where CVaR-QAOA with $\alpha=0.3$ is higher. For $N=80$, the methods differ less, apart from the means that contain a deviating run.

On the 3-regular graphs, the ten methods agree more closely at both sizes. The main metric differs by less than 0.3 percentage points between the methods. The approximation ratio shows a small but consistent order. It is highest for standard QAOA and for CVaR-QAOA with $\alpha=0.8$, decreases as $\alpha$ decreases, and is lowest for $\alpha=0.05$. CAT-QAOA is lower than standard QAOA by 0.3 to 0.4 percentage points, on all ten graphs. CAT-QAOA with $f=0.05$ is higher than CVaR-QAOA with the same tail fraction by 0.2 to 0.5 percentage points, also on all ten graphs. Thus, the objective that targets the mean gives the highest mean, and those that target the tail give a slightly lower mean. This difference does not appear in the main metric.

Figure~\ref{fig:hardware} shows the low-energy tail of the final samples, which contains the solutions closest to the optimum. On the two Hardware Grid classes with $N=48$, the curves of the methods separate. Without a field, CAT-QAOA with $f=0.1$ and CVaR-QAOA with $\alpha=0.3$ have the highest fractions. With a field, the two CAT-QAOA settings are among the highest. Standard QAOA is among the lowest in both. This separation comes mainly from the deviating runs. On the graphs without such a run, the curves of all methods are close to each other. For $N=80$ and on the 3-regular graphs, the curves nearly coincide, apart from one curve in Fig.~\ref{fig:hardware}\subref{fig:hw_e} that contains deviating runs. CAT-QAOA is thus comparable to the baselines on the hardware, with the same values of $f$ as in the simulations.

The small differences between the methods are a consequence of the regime of this experiment. The systems are large and the depth is small. Figure~\ref{fig:hardware_dist} shows that the final distributions are then bell-shaped, that their width is close to that of random guessing, and that their mean lies far from $\Cstar$. For such a distribution, lowering the mean energy, lowering the tail mean, and raising the mass below a quantile threshold all amount to shifting the whole distribution. The three objectives therefore change the parameters in similar directions. Consistent with this interpretation, the threshold of CAT-QAOA moved from 69--79\% of $\Cstar$ after $0.05$ million shots to 78--88\% at the end, depending on the problem and tail fraction, and did not reach the optimal level. In the classical simulations, the circuits are deep enough for the distribution to reach the optimal level, and the objectives then differ in their effect on the low-energy tail.

We therefore expect the advantage observed in the simulations to appear on hardware once deeper circuits can be executed, because the distribution then approaches the optimal level. Random 3-regular graphs are a further target. They showed the largest advantage in the simulations, but the 3-regular graphs of this experiment were restricted to edges that fit the lattice. A random 3-regular graph contains edges between distant qubits, and its embedding in the square lattice requires SWAP gates, which more than doubles the number of two-qubit gates. Once circuits with this overhead can be executed reliably, we expect a clearer advantage of CAT-QAOA on these graphs.

For CAT-QAOA, the hardware experiment establishes three points. First, it runs on up to 80 qubits without any additional circuit, measurement, or prior knowledge. Second, its threshold follows the measured distribution under noise, where the reachable energies are not known in advance. Third, its results are comparable to those of the baselines for all three classes and both sizes.

\section{Conclusion}\label{sec:conclusion}

In this paper, we propose CAT-QAOA, an objective function and a threshold rule for QAOA that target the probability of sampling optimal solutions. CAT-QAOA maximizes the probability mass below an energy threshold, smoothed by a Gaussian CDF with a fixed bandwidth. The threshold is the quantile of the recent measurement samples at a tail fraction $f$. All components operate in the classical parameter-update loop, so that the standard QAOA ansatz is preserved and no additional measurements are required.

We compared CAT-QAOA with standard QAOA and CVaR-QAOA on three problem classes at three sizes each, with the same shot budget, number of updates, and optimizer. CAT-QAOA with $f=0.05$ had a higher $\overlap$ than standard QAOA for every class and size, by 1.2 to 10.4 percentage points. CVaR-QAOA was a strong baseline with a suitable $\alpha$, but its best $\alpha$ ranged from $0.1$ to $0.5$ and changed with the size within one class. With a single fixed $f$, CAT-QAOA reached 93--100\% of the $\overlap$ of CVaR-QAOA with its best $\alpha$ on the Hardware Grid problems and 82--91\% on those with a field. On random 3-regular graphs, it exceeded this value by 8\% to 21\%. For $N=24$, a CAT-QAOA setting had the highest $\overlap$ on all ten graphs, and CAT-QAOA reached the final $\overlap$ of the best CVaR setting with about half of the training shots. On 48 and 80 superconducting qubits, CAT-QAOA ran without any change and performed comparably to the baselines at $p=3$, on the two Hardware Grid classes and on 3-regular graphs that fit the lattice.

The primary contribution of this work is a tail objective whose tail fraction does not have to be selected after the optimization. The best $\alpha$ of the CVaR objective depends on the problem and is found by scanning it. CAT-QAOA instead sets the tail fraction to a small value by design and is robust to this choice. The threshold follows the measured distribution toward lower energies without prior knowledge. Once it reaches the optimal level, the objective rewards $\overlap$ directly. The objective uses only the sampled bitstrings and their energies. Thus, it applies to any parameterized circuit that produces samples, including warm-started circuits~\cite{egger2021warm}. It also raises the probability of sampling a solution within one unit of the optimum. Such near-optimal solutions are useful in applications such as molecular docking~\cite{banchi2020docking,ding2024docking} and lattice protein folding~\cite{perdomoortiz2012lattice,babbush2014lattice,robert2021protein,irback2022folding}. In future work, we will address QUBO problems with constraints~\cite{lucas2014ising,koch2026qoblib}, the combination with parameter initialization methods~\cite{egger2021warm,sack2021annealing,montanezbarrera2025linear,brandao2018concentration,guo2026setting}, and a theoretical analysis of the objective under noisy measurements~\cite{barron2024provable,stilckfranca2021limitations}.

\begin{acknowledgments}
We acknowledge the Yonsei University Quantum Computing Project Group for providing support and access to the Quantum System One(Nighthawk r2 Processor), which is operated at Yonsei University. This work received partial support from multiple sources:
[1] Basic Science Research Program through the National Research Foundation of Korea (NRF), funded by the Ministry of Science and ICT (RS-2023-NR068116, RS-2025-03532992). [2] Institute for Information \& Communications Technology Promotion (IITP) grant funded by the Korea government (MSIP) (No. 2019-0-00003), which focuses on the research and development of core technologies for programming, running, implementing, and validating fault-tolerant quantum computing systems. [3] Korean ARPA-H Project via the Korea Health Industry Development Institute (KHIDI); Ministry of Health and Welfare, Republic of Korea (RS-2025-25456722). [4] Yonsei University Research Fund under project number 2025-22-0140. During the preparation of this work, the authors used Claude (Anthropic, Fable 5.2 and Opus 5.6) to debug code, organize the simulation and hardware data, and improve the grammar and readability of the manuscript.
\end{acknowledgments}

\makeatletter
\def\bibsection{%
  \par
  \begingroup
    \baselineskip26\p@
    \bib@device{\hsize}{72\p@}%
  \endgroup
  \nobreak\@nobreaktrue
  \addvspace{19\p@}%
}
\makeatother

\bibliography{references}

\onecolumngrid
\raggedbottom
\appendix
\section*{Appendix}

\section{Simulation settings}\label{app:settings}

Table~\ref{tab:classical_settings} lists the settings of the classical simulations. The perturbation size $c_k$ and the learning rate $a_k$ decay with the exponents recommended for SPSA in Refs.~\cite{spall1998implementation,spall2003introduction}. After 75\% of the training shots have been spent, the learning rate is halved to stabilize the late updates~\cite{bottou2018optimization}. For reproducibility, all problem instances were generated once with fixed seeds and are shared by all methods and runs. The Hardware Grid problems with and without a field use the same edge signs. The random 3-regular graphs use the ten consecutive graph seeds 2000 to 2009 for every size.

\section{Additional results}\label{app:additional}

\begin{figure}[H]
  \centering
  \includegraphics[width=0.985\textwidth]{fig3_legend.pdf}\\[2pt]
  \subfloat[Hardware Grid]{\includegraphics[width=0.985\textwidth]{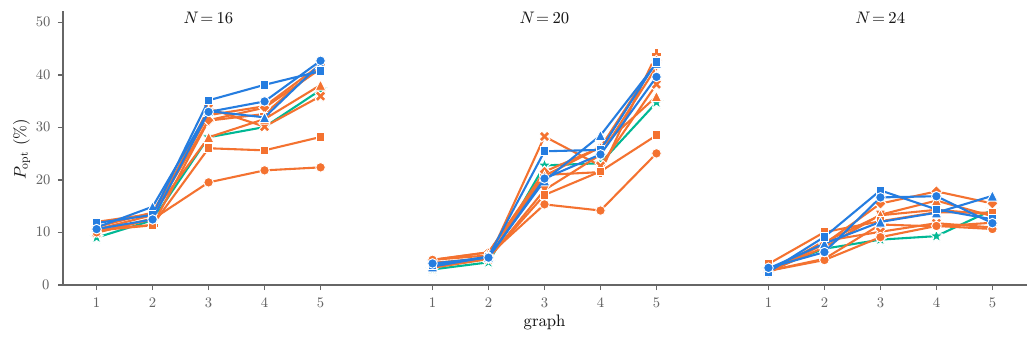}\label{fig:lattice_graphs_a}}\\
  \subfloat[Hardware Grid with field]{\includegraphics[width=0.985\textwidth]{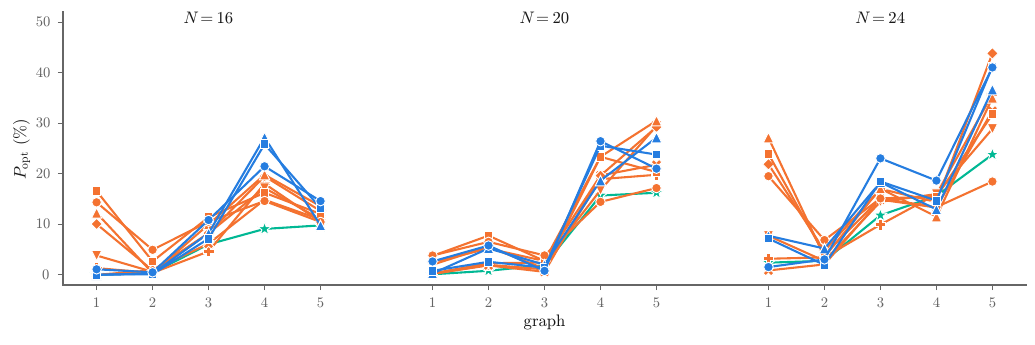}\label{fig:lattice_graphs_b}}
  \caption{Hardware Grid problems with $N=16$, $20$, and $24$. Colors denote the method, and marker shapes denote the tail fraction. (a) Seed-averaged $\overlap$ of every setting on each of the five graphs of each size, without a field. (b) The same with a field. For each size, the graphs are arranged in increasing order of $\overlap$ of standard QAOA. In (b), graph 1 for $N=16$ and graph 1 for $N=24$ are the two instances discussed in Sec.~\ref{sec:lattice}.}
  \label{fig:lattice_graphs}
\end{figure}

\begin{figure}[H]
  \centering
  \includegraphics[width=0.985\textwidth]{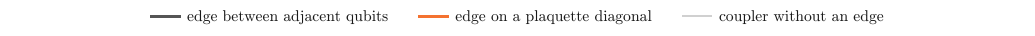}\\[4pt]
  \subfloat[$N=48$]{\includegraphics[width=0.985\textwidth]{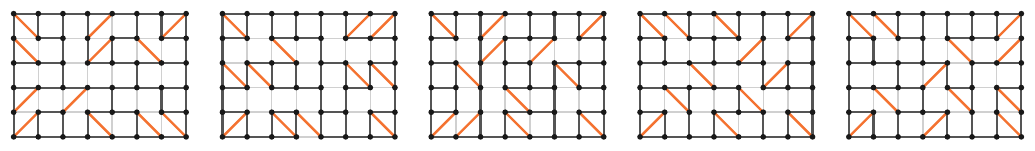}\label{fig:hw_graphs_a}}\\
  \subfloat[$N=80$]{\includegraphics[width=0.985\textwidth]{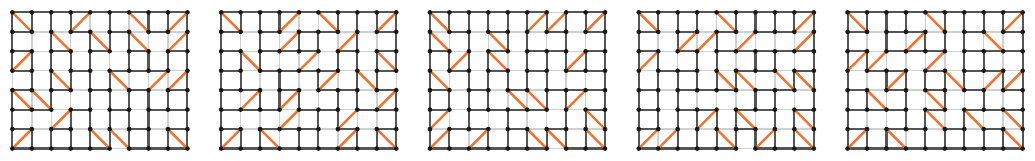}\label{fig:hw_graphs_b}}
  \caption{The ten 3-regular graphs of the hardware experiments on the square lattice of \texttt{ibm\_yonsei}. Dots denote qubits. (a) The five graphs with $N=48$ on $6\times8$ qubits. (b) The five graphs with $N=80$ on $8\times10$ qubits.}
  \label{fig:hw_graphs}
\end{figure}

Table~\ref{tab:diff} lists the differences in $\overlap$ between CAT-QAOA with $f=0.05$ and four references for each problem class and size. For the selection from held-out seeds, $\alpha$ is selected for each graph from the first five seeds, and the methods are compared on the other five. The two halves are then exchanged, and the two differences are averaged. Table~\ref{tab:wide} shows a wider scan of the tail fraction on subsets of the 3-regular graphs. Table~\ref{tab:hardware_tail} lists two further metrics of the hardware experiments. Figure~\ref{fig:lattice_graphs} shows $\overlap$ of every setting on each graph of the two Hardware Grid classes. Figure~\ref{fig:hw_graphs} shows the ten 3-regular graphs of the hardware experiments. In these graphs, every vertex has three edges, and every edge connects either two adjacent qubits or the two ends of a plaquette diagonal.

\begin{table}[H]
\centering\footnotesize
\caption{Settings of the classical simulations. The first four rows are specific to CAT-QAOA, and all other rows are shared by the three methods.}
\label{tab:classical_settings}
\begin{tabular}{@{}ll@{}}
\toprule
Quantity & Setting \\
\midrule
Tail fraction $f$ & $0.05$, $0.1$, $0.2$ \\
Bandwidth $h_\star$ & $1.25$ \\
Threshold interval $K_T$ & 10 updates \\
Threshold window $W$ & 10 updates ($10{,}000$ samples) \\
\midrule
Samples per evaluation $N_s$ & 500 \\
Initial shots $N_0$ & $1000$ \\
Training-shot budget $B$ & $2{,}201{,}000$ ($2200$ updates) \\
Perturbation size $c_k$ & $0.1/k^{0.101}$ \\
Learning rate $a_k$ & $0.5/(k+80)^{0.602}$ \\
Late learning-rate reduction & factor $0.5$ after $75\%$ of the budget \\
Adam decay rates & $0.9$ and $0.999$, $\epsilon=10^{-8}$ \\
Saving interval & $20{,}000$ shots \\
Averaged vectors $L$ & 5 \\
Initial angles & $\gamma_\ell\sim U[0,2\pi)$, $\beta_\ell\sim U[0,\pi/2)$ \\
\bottomrule
\end{tabular}

\end{table}

\begin{table}[H]
\centering\footnotesize
\caption{Mean difference in $\overlap$ (percentage points) between CAT-QAOA with $f=0.05$ and four references, for each problem class and size. The numbers in parentheses give the number of graphs on which CAT-QAOA is higher. For CVaR-QAOA, $\alpha$ is equal to $f$, selected from held-out seeds, or selected for each graph from the final results. The last selection favors CVaR-QAOA.}
\label{tab:diff}
\begin{tabular}{@{}lc@{\hspace{2.5em}}c@{\hspace{2.5em}}c@{\hspace{2.5em}}c@{\hspace{2.5em}}c@{}}
\toprule
 & & & \multicolumn{3}{c}{CVaR-QAOA with} \\
\cmidrule(l){4-6}
Problem class & $N$ & Standard QAOA & $\alpha=0.05$ & $\alpha$ from held-out seeds & $\alpha$ for each graph \\
\midrule
Hardware Grid & 16 & $+$3.4 (5/5) & $+$9.5 (4/5) & $+$1.3 (4/5) & $-$0.3 (2/5) \\
 & 20 & $+$1.2 (4/5) & $+$5.8 (3/5) & $-$0.9 (3/5) & $-$3.1 (0/5) \\
 & 24 & $+$2.6 (3/5) & $+$3.3 (5/5) & $-$0.4 (1/5) & $-$1.6 (1/5) \\
\addlinespace
Hardware Grid with field & 16 & $+$4.6 (5/5) & $-$1.3 (3/5) & $-$2.1 (2/5) & $-$3.6 (2/5) \\
 & 20 & $+$4.4 (4/5) & $+$2.2 (2/5) & $-$0.8 (2/5) & $-$2.5 (1/5) \\
 & 24 & $+$6.2 (4/5) & $+$2.8 (3/5) & $-$2.5 (2/5) & $-$4.7 (2/5) \\
\addlinespace
Random 3-regular & 12 & $+$9.9 (8/10) & $+$40.8 (10/10) & $+$4.1 (8/10) & $+$2.5 (8/10) \\
 & 18 & $+$10.4 (10/10) & $+$15.1 (10/10) & $+$7.0 (10/10) & $+$3.5 (9/10) \\
 & 24 & $+$9.9 (10/10) & $+$11.1 (10/10) & $+$6.1 (9/10) & $+$3.4 (8/10) \\
\bottomrule
\end{tabular}

\end{table}

\begin{table}[H]
\centering\footnotesize
\caption{Mean $\overlap$ (\%) for a wider range of tail fractions on subsets of the 3-regular graphs. A dash indicates a setting that was not run.}
\label{tab:wide}
\begin{tabular}{@{}l@{\hspace{2em}}*{7}{c@{\hspace{1.4em}}}c@{}}
\toprule
 & \multicolumn{7}{c}{Tail fraction ($f$ or $\alpha$)} & \\
\cmidrule(lr){2-8}
 & 0.02 & 0.05 & 0.1 & 0.2 & 0.3 & 0.5 & 0.7 & Standard \\
\midrule
\multicolumn{9}{@{}l}{3-regular, $N=18$ (5 graphs)} \\
CAT & 43.3 & 43.8 & 43.7 & 40.2 & 37.6 & 34.5 & 30.4 & 32.9 \\
CVaR & 17.2 & 25.7 & 30.2 & 38.1 & 37.5 & 36.6 & 33.7 & \\\addlinespace
\multicolumn{9}{@{}l}{3-regular, $N=24$ (3 graphs)} \\
CAT & 37.4 & 35.4 & 35.3 & 33.6 & 32.0 & -- & -- & 23.7 \\
CVaR & -- & 23.2 & 25.4 & 26.6 & 28.6 & 30.5 & 27.6 & \\
\bottomrule
\end{tabular}

\end{table}

\begin{table}[H]
\centering\footnotesize
\caption{Two further metrics of the hardware experiments on \texttt{ibm\_yonsei} at $p=3$, for each problem class and size, averaged over the five graphs. The highest value in each row is in bold. A dash indicates a setting that was not run in the same session as the other methods.}
\label{tab:hardware_tail}
\begin{tabular}{@{}lc@{\hspace{1.2em}}cccccccccc@{}}
\toprule
 & & \multicolumn{2}{c}{CAT-QAOA, $f$} & \multicolumn{7}{c}{CVaR-QAOA, $\alpha$} & \\
\cmidrule(lr){3-4}\cmidrule(lr){5-11}
Metric and problem class & $N$ & 0.05 & 0.1 & 0.05 & 0.1 & 0.2 & 0.3 & 0.5 & 0.7 & 0.8 & Standard \\
\midrule
\multicolumn{12}{@{}l}{Mean of the best 5\% of the final samples, relative to $C^{*}$ (\%)} \\
\quad Hardware Grid & 48 & 85.07 & 88.05 & -- & -- & 88.02 & \textbf{88.34} & 87.20 & 84.92 & 84.87 & 87.16 \\
\quad  & 80 & 81.39 & 81.39 & -- & -- & \textbf{83.01} & 81.36 & 81.37 & 81.37 & 81.39 & 81.31 \\
\quad Hardware Grid with field & 48 & 89.94 & \textbf{90.50} & -- & -- & 89.96 & 88.14 & 89.95 & 86.73 & 89.90 & 89.43 \\
\quad  & 80 & 86.31 & 86.46 & -- & -- & 84.08 & 86.54 & 86.57 & 86.65 & \textbf{86.91} & 86.50 \\
\quad 3-regular & 48 & 88.29 & 88.27 & 88.27 & 88.29 & \textbf{88.30} & 88.27 & 88.28 & 88.27 & 88.28 & 88.23 \\
\quad  & 80 & 86.16 & 86.16 & 86.14 & 86.20 & 86.19 & 86.17 & \textbf{86.21} & 86.16 & 86.18 & 86.17 \\
\addlinespace
\multicolumn{12}{@{}l}{Expected best of 1000 samples, relative to $C^{*}$ (\%)} \\
\quad Hardware Grid & 48 & 90.89 & 93.79 & -- & -- & 93.80 & \textbf{93.99} & 93.04 & 90.79 & 90.72 & 92.95 \\
\quad  & 80 & 86.39 & 86.38 & -- & -- & \textbf{88.01} & 86.29 & 86.30 & 86.36 & 86.37 & 86.24 \\
\quad Hardware Grid with field & 48 & 94.22 & 94.21 & -- & -- & \textbf{94.29} & 92.85 & 94.27 & 91.32 & 93.94 & 93.97 \\
\quad  & 80 & 90.45 & 90.54 & -- & -- & 88.21 & 90.62 & 90.62 & 90.66 & \textbf{90.79} & 90.50 \\
\quad 3-regular & 48 & \textbf{93.98} & 93.85 & 93.87 & 93.91 & 93.84 & 93.87 & 93.87 & 93.82 & 93.90 & 93.73 \\
\quad  & 80 & 90.84 & 90.81 & 90.86 & \textbf{90.91} & 90.83 & 90.80 & 90.87 & 90.75 & 90.81 & 90.85 \\
\bottomrule
\end{tabular}

\end{table}

\end{document}